\documentclass[12pt]{article}
\usepackage{amsmath,amssymb,exscale,cancel}
\usepackage{slashed}

\usepackage{amsmath}
\usepackage{graphicx}
\usepackage{epsfig}
\usepackage{multicol}
\usepackage{color}
\usepackage{mathrsfs}
\usepackage{blindtext}
 \usepackage{fancyhdr}
\usepackage{hyperref}
\usepackage{cite}
\usepackage{mathtools}

\usepackage{floatrow}

\usepackage{graphicx}
\usepackage{sidecap}

\usepackage[latin1]{inputenc} 

\usepackage{multicol}  
 
 \usepackage{titlesec}
 
 \usepackage{rotating,slashed,xcolor,amsfonts,expdlist,charter}

\numberwithin{equation}{section}

\usepackage{xcolor}
\usepackage{sectsty}

\usepackage{mdframed}
\usepackage{titletoc}

\numberwithin{equation}{section}

\usepackage{xcolor}
\usepackage{sectsty}

\usepackage{mdframed}
\usepackage{titletoc}

\definecolor{secnum}{RGB}{13,151,225}
\definecolor{ptcbackground}{RGB}{212,237,252}
\definecolor{ptctitle}{RGB}{0,177,235}

\titlecontents{lsection}
  [5.8em]{\sffamily}
  {\color{secnum}\contentslabel{2.3em}\normalcolor}{}
  {\titlerule*[1000pc]{.}\contentspage\\\hspace*{-5.8em}\vspace*{5pt}%
    \color{white}\rule{\dimexpr\textwidth-15.5pt\relax}{1pt}}

\usepackage{hyperref}
\hypersetup{colorlinks,bookmarksopen,bookmarksnumbered,citecolor=rossos,
linkcolor=redy,pdfstartview=FitH,urlcolor=green-go}
\usepackage{slashed}

\definecolor{blus}{cmyk}{1,0.9,0,0.1}
\definecolor{verdes}{cmyk}{0.99,0,0.59,0.65}
\definecolor{rossos}{cmyk}{0,1,1,0.55}
\definecolor{redy}{cmyk}{0,1,1,0.7}
\definecolor{greeny}{cmyk}{0.99,0,0.59,0.98}
\definecolor{green-go}{cmyk}{0.79,0,0.59,0.5}

\usepackage{titlesec}

\newcommand{\beq}{\begin{equation}}
\newcommand{\eeq}{\end{equation}}

\def\hhref#1{\href{http://arxiv.org/abs/#1}{arXiv:#1}} % in bibliography

 \def\Lag{\mathscr{L}}
 
\newcommand{\tmtextbf}[1]{{\bfseries{#1}}}
\newcommand{\tmtextrm}[1]{{\rmfamily{#1}}}
\newcommand{\bp}{\bar M_P}

\newcommand{\figdir}{plots}
\def\be{\begin{equation}}
\def\ee{\end{equation}}
\def\ba{\begin{array} }

\def\bac{\begin{array} {c}}
\def\bacc{\begin{array} {cc}}
\def\baccc{\begin{array} {ccc}}
\def\bacccc{\begin{array} {cccc}}
\def\ea{\end{array}}
\def\bea{\begin{eqnarray}}
\def\eea{\end{eqnarray}}

\definecolor{red}{rgb}{1,0,0}

\def\psl{\hbox{\hbox{${p}$}}\kern-1.9mm{\hbox{${/}$}}}
\def\dsl{\hbox{\hbox{${\partial}$}}\kern-2.2mm{\hbox{${/}$}}}
\def\Dsl{\hbox{\hbox{${D}$}}\kern-2.6mm{\hbox{${/}$}}}

\newcommand{\gappeq}{{\rlap{{\raise}.5ex\text{\ensuremath{>}}}{{\lower}.5ex\text{\ensuremath{\sim}}}}}
\newcommand{\lappeq}{{\rlap{{\raise}.5ex\text{\ensuremath{<}}}{{\lower}.5ex\text{\ensuremath{\sim}}}}}
\newcommand{\I}{\tmtextrm{1{\kern}-.24em l}}

\newcommand{\gt}{\tilde g}

\begin{document}
\topmargin -1.0cm
\oddsidemargin 0.9cm
\evensidemargin -0.5cm

{\vspace{-1cm}}
\begin{center}

\vspace{-1cm}

 {\fontsize{19.8pt}{18pt}\selectfont \tmtextbf{ 
\color{rossos} \hspace{-0.9cm}    \\
Peccei-Quinn Supercooled Phase transitions, Gravity  and Radiative Symmetry Breaking 
 \hspace{-1.6cm}}} {\vspace{.5cm}}\\

\vspace{1.3cm}

{\large{\bf   Hamdan Ahmad, Filippo Cutrona {\rm and} Alberto Salvio}}

{\em  

\vspace{0.6cm}

Physics Department, University of Rome and INFN Tor Vergata, Italy\\

%
%\vspace{.4cm}
%
%%\today 
%
%\vspace{0.4cm}
% 
%
%
%\vspace{0.2cm}
%
 \vspace{1.5cm}

%\vspace{.3cm}
%
%
% 
%
%
}
%\vspace{0.cm}
%
%
\end{center}

%
% \begin{\large abstract}
% 
\noindent ---------------------------------------------------------------------------------------------------------------------------------
\begin{center}
{\bf \large Abstract}
\end{center}
\noindent   We perform a general analysis of Peccei-Quinn (PQ) first-order phase transitions (FOPTs) in theories with radiative mass generation and radiative symmetry breaking (RSB), focusing on the region of parameter space that is relevant for gravitational-wave (GW) production.  We adopt a model-independent approach that is valid when a quantity (which is computable once the model is specified) is small enough. Special attention is paid to the classic range of the PQ scale $f_a$ that is allowed by observations and we study the  nucleation and the duration of the FOPTs, including the effect of gravity. We also show that reheating is fast in the above-mentioned range of $f_a$ when Einstein gravity can be in its regime of validity. Then, the corresponding GW spectrum is studied and compared with the sensitivities of several current and proposed GW detectors. It is found that some regions of the parameter space have already been probed by LIGO, Virgo and KAGRA and other regions will be tested by future GW observations. Moreover, we propose a general solution to the axion-quality problem that is based on the softening of gravity at energies well below the Planck mass and show that a softening of gravity, which can render the Higgs mass natural, does not reduce the amplitude of the GW spectrum for values of $f_a$ of observational interest. This solution can be embedded in a theory of gravity where  also the Planck mass is radiatively generated and the value of the cosmological constant can be understood.  

\vspace{0.7cm}

\noindent---------------------------------------------------------------------------------------------------------------------------------

  \vspace{-0.9cm}
  
  \newpage 
\tableofcontents

\noindent

\vspace{0.5cm}

\noindent ---------------------------------------------------------------------------------------------------------------------------------

\section{Introduction}\label{Introduction}

A surprising feature of the Standard Model (SM) is the fact  that the Lagrangian  of strong interactions respects CP, while the Yukawa interactions violate it: the {\it possible} CP-violating  $\theta$ angle, which includes the effect of the phases of the quark mass matrix, 
is strongly constrained by experiments (for a review see~\cite{DiLuzio:2020wdo}). 

Peccei and Quinn proposed a possible solution of this ``strong-CP problem"~\cite{Peccei:1977hh}: they introduced a global chiral U(1) symmetry (the ``PQ symmetry", U(1)$_{\rm PQ}$ henceforth), under which some  colored particles transform. 
These can be the SM quarks and/or some extra (still unobserved) quarks.  Since U(1)$_{\rm PQ}$  is anomalous, $\theta$ can be reabsorbed by a quark-field redefinition and, therefore, cannot affect any physical observable. The corresponding pseudo Goldstone boson~\cite{Weinberg:1977ma}, called the axion, can be a good dark matter (DM) candidate~\cite{Preskill:1982cy}.

The axion interactions are measured by powers of the ratio between  the characteristic energy of the process under study and the PQ scale $f_a$. Therefore, the lack of axion detection implies a lower bound on $f_a$, which typically turns out to be quite stringent, around $f_a\gtrsim10^8$\,GeV (see e.g.~\cite{Raffelt:1999tx}). This implies a high-scale extension of the SM, which we cannot probe at accelerators.

On the other hand, cosmology offers the possibility of testing SM extensions at energies much higher than those accessible at accelerators. An example is provided by FOPTs: they leave potentially observable footprints in the form of GWs even when the corresponding symmetry breaking scale is much higher than the electroweak scale. Furthermore, FOPTs can be evidence for new physics because the SM does not feature this type of transitions in cosmological settings. In particular, the LIGO-Virgo-KAGRA (LVK) collaborations have already provided data (and plan to provide new data soon)~\cite{LIGOScientific:2026mjf,LIGOO5,KAGRA:2021kbb,LIGOScientific:2023vdi}, which can probe the large scale $f_a$ if the corresponding FOPT is strong enough. 

There are several constructions in the landscape of axion models~\cite{DiLuzio:2020wdo} and only a subset satisfy this condition. The requirement of radiative mass generation and radiative symmetry breaking (RSB)~\cite{Coleman:1973jx,Gildener:1976ih}  leads to supercooled (and strong) FOPTs~\cite{Salvio:2023qgb,Salvio:2023ext} and, consequently, PQ RSB can lead to GWs that are observable by LVK. However, it is difficult to understand the general predictions of PQ RSB and distinguish them from the specific predictions of specific models (see e.g.~\cite{DelleRose:2019pgi,VonHarling:2019rgb,Ghoshal:2020vud}). One of the purposes of this work is to shed light on the model-independent predictions of the PQ FOPT that are testable at current and future GWs detectors. Therefore, here we perform a general analysis including an arbitrary field content and all terms in the Lagrangian compatible with classical scale invariance, both in the matter and the gravity sector.

There is an issue that relates Einstein gravity,  U(1)$_{\rm PQ}$ and the axion: it is expected that non-perturbative Planckian corrections spoil all global symmetries in Einstein's theory. Therefore, U(1)$_{\rm PQ}$ is expected to be spoiled too.  Indeed, it is known that non-perturbative effects in Einstein gravity (described by Euclidean wormholes) violate U(1)$_{\rm PQ}$~\cite{Abbott:1989jw} and lead to the ``axion-quality problem"~\cite{Georgi:1981pu} . A number of works claimed that the axion-quality problem can be solved in specific models where, via elaborated constructions,  the above-mentioned corrections are suppressed (see 
e.g.~\cite{Ardu:2020qmo,Darme:2021cxx,Darme:2022uzl,DiLuzio:2026vhj,Bandyopadhyay:2026agz}). Here we investigate a possible model-independent solution in the class of viable RSB axion theories, which is based on the softening of the gravitational interactions below the Planck (energy) scale~\cite{Giudice:2014tma,Salvio:2016vxi}: when the gravitational interactions remain very weak at the Planck scale, the above-mentioned corrections are highly suppressed.

This work is organized as follows. In Sec.~\ref{General framework} we define the general class of RSB axion theories, which feature a classical scale invariance that is broken by quantum corrections. Since gravity is included we also discuss the regime of validity of the effective field theory. In Sec.~\ref{Supercooled Peccei-Quinn phase transitions} we discuss the strong (and sufficiently delayed) PQ FOPTs with RSB. Sec.~\ref{Reheating after Peccei-Quinn phase transitions} investigates  the subsequent  reheating after these PQ FOPTs. Heating the universe after a delayed FOPT  is compulsory and we  study in particular if reheating is fast. We turn to the GW predictions of these theories in Sec.~\ref{Gravitational-wave predictions} taking into account the expansion of the universe during the FOPT and comparing the theoretical predictions with the sensitivities of several current and planned GW detectors. Finally, in Sec.~\ref{Gravity and the axion-quality problem} we discuss the softened-gravity approach to the axion-quality problem, how to implement it in the RSB scenario, how to address other SM problems in this framework and the impact of such softening on the GW spectrum. We offer our conclusions in Sec.~\ref{Conclusions}.

\section{General framework}\label{General framework}

Let us start describing the RSB matter sector, which  includes the fields responsible for the breaking of U(1)$_{\rm PQ}$ and the fields with sizable coupling with them. The latter fields should include the SM fields because the PQ sector has necessarily sizable interactions  with the SM, at least  through gluons. So the SM is part of the RSB theory. We consider the most general no-scale  matter Lagrangian that includes the above-mentioned fields\footnote{We use the mostly minus convention for the metric.}:
\begin{equation}
    \label{eq:noscaleL}
    \Lag^{\rm ns}_{\rm matter}\equiv-\frac{1}{4}F_{\mu \nu}^MF^{\mu \nu}_M+ \frac{1}{2}(D_\mu \phi)_a (D^\mu \phi)_a + \bar{\psi}_ji\slashed{D}\psi_j - \frac{1}{2}(Y_{ij}^a \psi_i\psi_j\phi_a+ \text{h.c.})-V_{\rm ns}(\phi),
\end{equation}
We allow for generic numbers 
of real scalars $\phi_a$,   Weyl fermions $\psi_j$ and vectors $V^M_\mu$ (with field strength $F_{\mu\nu}^M$), respectively. 
%The gauge fields $V^M_\mu$ are used to build the covariant derivatives \begin{equation}
%    \label{eq:covD}
%D_\mu\phi_a=\partial_\mu\phi_a+i\theta_{ab}^MV_\mu^M\phi_b,\hspace{1cm} D_\mu\psi_j=\partial_\mu\psi_j+it_{jk}^MV_\mu^M\psi_k
%\end{equation}
%($\theta^M$ and $t^M$ are the generators of the gauge group in the scalar and fermion representations, respectively)
$\Lag^{\rm ns}_{\rm matter}$ is invariant under the gauge group. 
%We include the gauge couplings in the generators. 
%Since all scalars are real, the Hermitian matrices $\theta^M$ are all antisymmetric and purely imaginary. 
The Yukawa couplings $Y^a_{ij}$  are symmetric in $i\leftrightarrow j$,  
\begin{equation}
    \label{eq:noscaleV}
    V_{\rm ns}(\phi) = \frac{\lambda_{abcd}}{4!}\phi_a\phi_b\phi_c\phi_d
\end{equation}
is the no-scale scalar potential and the $\lambda_{abcd}$ are the quartic couplings, which are totally symmetric in any exchange of $abcd$.  

RSB occurs when the scalar potential develops a flat direction at a certain value $\tilde \mu$ of the  renormalization scale $\mu$. We parameterize this direction by a scalar, the ``flat-direction field" $\chi$,  as $\phi_a=\chi\nu_a$, where $\nu$ is a unit vector, i.e.~$\nu_a\nu_a=1$. Along $\nu$ the RG-improved potential $V$ is
\begin{equation}
   V(\chi)=\frac{\lambda_\chi(\mu)}{4}\chi^4,\hspace{1cm}
    \lambda_\chi(\mu)\equiv\frac{1}{3!}\lambda_{abcd}(\mu) \nu_a\nu_b\nu_c\nu_d.
\end{equation}
The requirement that the flat direction occurs at $\mu=\tilde\mu$  corresponds to $\lambda_\chi(\tilde \mu)=0$.
The one-loop quantum effective potential renormalized at $\mu=\tilde\mu$ is  then
\begin{equation}
\label{eq:1loopP}
    V_q(\chi)= \frac{\bar{\beta}}{4}\left(\log\frac{\chi}{\chi_0}-\frac{1}{4}\right)\chi^4, \qquad   \bar{\beta}\equiv \left[\mu \frac{d\lambda_\chi}{d\mu}\right]_{\mu=\tilde{\mu}}
\end{equation}
and $\chi_0$ is the radiatively induced scale.
 In order for the stationary point $\chi_0$ to be the minimum of $V_q$ we require $\bar \beta>0$. Then $\delta\chi\equiv\chi-\chi_0$ radiatively obtains a mass $m_\chi= \sqrt{\bar{\beta}}\chi_0$.

  This non-trivial minimum can generically break global and/or local symmetries and generate the  particle masses. PQ symmetry breaking can also be induced if there is a term in the Lagrangian of the form
   \be  \Lag_{\chi}^{\rm PQ} = \lambda_{\chi ab}(\tilde\mu) \chi^2 \phi_a^{\rm PQ}\phi_b^{\rm PQ},\label{portal} \ee  
 where the $\phi_a^{\rm PQ}$ are the scalars whose VEVs are responsible for PQ symmetry breaking and the  $\lambda_{\chi ab}$ are some quartic couplings. Indeed,  by evaluating this term at $\chi=\chi_0$ we obtain a squared-mass matrix $-2\lambda_{\chi ab}(\tilde\mu) \chi_0^2$ for the $\phi_a^{\rm PQ}$, which can trigger PQ symmetry breaking for an appropriate choice of the $\lambda_{\chi ab}$. It is clear that we cannot use this mechanism when $\chi_0$ is much below the PQ scale $f_a$ and demand the validity of perturbation theory at the same time. We introduce an angle $\alpha_{\rm PQ}$ such that  
 \begin{equation}
		f_a = s_\alpha \chi_0,
		\qquad
		s_\alpha \equiv \sin\alpha_{\rm PQ}.
		\label{eq:chi0}
	\end{equation}
	The angle $\alpha_{\rm PQ}$ is typically of order of the leading mixing angle between the $\phi_a^{\rm PQ}$ and $\chi$. 
	% consider $\phi_a^{\rm PQ} = s_a \chi$
	When $s_\alpha =1$ the $\phi_a^{\rm PQ}$ include $\chi$, when $s_\alpha =0$ the $\phi_a^{\rm PQ}$ and $\chi$ are separated and PQ RSB does not occur.

Let us  now discuss gravity. The corresponding Lagrangian will include generic no-scale non-minimal couplings between the scalars $\phi_a$ and\footnote{In our conventions the Riemann tensor $R_{\mu\nu\,\,\, \sigma}^{\quad \rho}$, the Ricci tensor $R_{\mu\nu}$ 
and $R$ are, respectively, $$R_{\mu\nu\,\,\, \sigma}^{\quad \rho} \equiv \partial_{\mu} \Gamma_{\nu \, \sigma}^{\,\rho}- \partial_{\nu} \Gamma_{\mu \, \sigma}^{\,\rho} +  \Gamma_{\mu \, \tau}^{\,\rho}\Gamma_{\nu \,\sigma }^{\,\tau}- \Gamma_{\nu \, \tau}^{\,\rho}\Gamma_{\mu \,\sigma }^{\,\tau}, \quad R_{\mu\nu} \equiv R_{\rho\mu\,\,\, \nu}^{\quad \rho},\quad R\equiv g^{\mu\nu}R_{\mu\nu},$$
where $\Gamma_{\mu \, \sigma}^{\,\rho}$ is the Levi-Civita connection.} $R$, parameterized by dimensionless coefficients $\xi_{ab}$~\cite{Cutrona:2026bwy,Joti:2017fwe,Salvio:2023blb,Cutrona:2026mxm,Kim:2026zna}. At low energies the gravity Lagrangian is given by 
 \be \Lag_{\rm gravity} = -\frac{\bp^2}{2} R -\frac12\xi_{ab} \phi_a\phi_b R  - \Lambda_0+..., \label{Lgravity}\ee  
 where $\bp$ is the reduced Planck mass, $\Lambda_0$ is a contribution to the cosmological constant and the dots represent terms that are suppressed at low energies. The dimensionful  low-energy parameters $\bp$ and $\Lambda_0$ can also  be the result of dimensional transmutation, as will be discussed in Sec.~\ref{Gravity and the axion-quality problem}. Before that section we assume that the terms in the dots of~\eqref{Lgravity} are negligible. 
  Note that the full cosmological constant also receives a contribution from the minimum of the quantum effective potential and at the one-loop level is
\be  \Lambda = \Lambda_0-\frac1{16}\bar\beta\chi_0^4, \ee 
which matches the observed value of the dark energy for an appropriate value of $\Lambda_0$. The $\xi_{ab}$ are needed for the renormalization of the theory on a curved background even if only quantum corrections due to matter fields are considered~\cite{BirrellDavies}.

The effective Lagrangian renormalization-group-improved along the flat direction $\nu$ contains a non-minimal coupling of the form
%\mathscr{L}_{\rm eff} \supset
\be  -\frac12 \xi(\mu) \chi^2 R, \qquad \xi(\mu) \equiv \xi_{ab} \nu_a\nu_b. \ee
RSB occurs at $\mu=\tilde\mu$ so we will take into account $\xi(\tilde\mu)$, which we simply call $\xi$.

Also, the full theory can include a matter sector that is not classically scale invariant. In general the full action is  then 
\be S = \int d^4x\sqrt{|\det \hat g|}(\Lag_{\rm matter} +\Lag_{\rm gravity}),  \ee
where $\det \hat g$ is the determinant of the metric and $\Lag_{\rm matter}$ includes both $\Lag^{\rm ns}_{\rm matter}$ and the contribution of the matter sector that is not classically scale invariant, if any.

In the absence of other ingredients able to UV complete gravity this theory is an effective field theory valid only up to energies below a cutoff $\Lambda_J$, which cannot be larger than the ``effective reduced Planck mass",  $\sqrt{\bp^2+\xi \chi^2}$, where here $\chi$ is a generic background value. If $\xi$ is large $\Lambda_J$ can be considerably smaller~\cite{BurgessLeeTrott,BarbonEspinosa,Burgess:2010zq,Hertzberg,Burgess:2014lza,BezrukovMagnin}. Ref.~\cite{BezrukovMagnin} showed in particular that the cutoff depends on the background field value of the flat-direction field and is 
\be \Lambda_J (\chi) = \min\Bigg(
\frac{\bp^2+\xi\chi^2+6\xi^2\chi^2}{\xi\sqrt{\bp^2+\xi\chi^2}}, \sqrt{\bp^2+\xi \chi^2}\Bigg)
%\qquad
%\frac{\Lambda_J(\chi_0)}{\chi_0}\ge2\sqrt6 .
\label{eq:LambdaJ}
\ee 
or an even lower value in the presence of gauge fields: Refs.~\cite{BezrukovMagnin,Bezrukov:2011sz} showed, for $\xi$ positive and sizable, that the gauge sector has a cutoff 
\begin{equation}
		\Lambda_{\rm gauge}\approx\max\left(\bp/\xi,\ \chi\right).
		\label{eq:Lgauge}
	\end{equation}

\section{Supercooled Peccei-Quinn phase transitions}\label{Supercooled Peccei-Quinn phase transitions}

To study the PQ FOPT we consider the theory at finite temperature $T$. Refs.~\cite{Witten:1980ez,Salvio:2023qgb,Salvio:2023ext,Banerjee:2024cwv,Salvio:2024upo,Salvio:2026bco} showed that RSB is always associated with a supercooled FOPT, at least in Einstein gravity with minimal coupling to matter, meaning that $T\ll \chi_0$  for the values of $T$ of interest in the FOPT.  A huge positive $\xi$, however, can lead to a parameter space where supercooling does not occur, as discussed in~\cite{Cutrona:2026bwy}. 
In this work we are interested in supercooled FOPTs for the reasons explained in Sec.~\ref{Introduction}, so, while we also consider large values of $\xi$, when $\xi>0$, we do not take $\xi$ so large that the FOPT is not supercooled.

In supercooled FOPTs with RSB the finite-$T$ effective potential $V_{\rm eff}$ is well described by the one-loop approximation (if the usual $T=0$ perturbativity conditions hold)~\cite{Salvio:2023qgb,Salvio:2023ext,Salvio:2026bco} and in the Landau gauge reads
\be V_{\rm eff}(\chi,T) = V_q(\chi) +\frac{T^4}{2\pi^2}\left(\sum_b n_b J_B(m_b^2(\chi)/T^2)-2\sum_f J_F(m_f^2(\chi)/T^2)\right)+\Lambda_0.  \label{VeffSumm}  \ee
The $m_b$ and $m_f$ are the background-dependent bosonic and fermionic masses, respectively, the sum over $b$ runs over all bosonic degrees of freedom ($n_b=1$ for a real scalar and $n_b=3$ for a real vector), while the  sum over $f$   runs over the fermion degrees of freedom. Also,   
\bea \, \hspace{-1cm}J_B(x)\equiv \int_0^\infty dp\, p^2 \log\left(1-e^{-\sqrt{p^2+x}}\right)&=&-\frac{\pi^4}{45}+\frac{\pi^2}{12} x -\frac{\pi}{6} x^{3/2} -\frac{x^2}{32} \log\left(\frac{x}{a_B}\right) + O(x^3), \label{JBdef}\\
\hspace{-1cm}J_F(x)\equiv \int_0^\infty dp\, p^2 \log\left(1+e^{-\sqrt{p^2+x}}\right)&=& \frac{7\pi^4}{360}-\frac{\pi^2}{24} x -\frac{x^2}{32} \log\left(\frac{x}{a_F}\right) + O(x^3) \label{JFdef},\eea
 where $a_B = 16\pi^2 \exp(3/2-2\gamma_E)$, $a_F = \pi^2 \exp(3/2-2\gamma_E)$ and  $\gamma_E$ is the Euler-Mascheroni constant.
 Supercooling also guarantees that the derivative and curvature loop corrections to the effective action can be neglected~\cite{Salvio:2023qgb,Salvio:2023ext,Cutrona:2026bwy}.

When the FOPT starts, bubbles created are diluted by the expansion of the universe and they cannot collide before $T$ reaches the nucleation temperature $T_n$, which we define as the temperature at which the false-vacuum decay rate per unit volume $\Gamma$  becomes  $H_I^4$. A positive and large value of $\xi$ enlarges the region of the parameter space where $T_n$ exists~\cite{Cutrona:2026bwy,datasetg}; in our terminology the new region opened by $\xi$ is made by ``gravitational cells", while the other region already present at $\xi=0$ is made by ``thermal cells". A negative value of $\xi$ does not lead to any  gravitational cell and substantially leaves the region made by the thermal cells  unmodified~\cite{Salvio:2023qgb,Salvio:2023ext,Cutrona:2026bwy,dataset,datasetg}.

For a given solution for $T_n$, in the presence of supercooling the inverse duration $\beta$ of the FOPT is~\cite{Caprini:2015zlo,Caprini:2018mtu,vonHarling:2019gme} 
  \be\beta = \left[\frac1{\Gamma}\frac{d\Gamma}{dt}\right]_{t_n}, \label{betaDef}\ee 
  where   $t_n$ is the value of the cosmic time $t$ when $T=T_n$.

\subsection{A recap of the (improved) supercool expansion}

One can redefine the effective potential to include the effect of the non-minimal coupling
\be \bar V_{\rm eff}(\chi,T)\equiv V_{\rm eff}(\chi,T)-6\xi H_I^2\chi^2-V_{\rm eff}(0,T), \label{barVdef}\ee
where
\be H_I = \frac{\sqrt{\bar\beta} \chi_0^2}{4\sqrt{3}\bp}\label{Hif}\ee
is the Hubble rate after supercooling, but before the false-vacuum decay has taken place,  and  
 the last term in~\eqref{barVdef} was added to enforce the conventional condition $\bar V_{\rm eff}(0,T)=0$.

As explained in~\cite{Salvio:2023qgb,Salvio:2023ext,Cutrona:2026bwy}, when the following  quantity is small enough one can approximate $J_B$ and $J_F$ with the first few terms in the small-$x$ expansions in~\eqref{JBdef}-\eqref{JFdef}:
\be \epsilon_g \equiv \epsilon - \frac{24g^2\xi H_I^2}{\bar\beta \, T^2 X} = \epsilon \left(1- s_\xi e^{2(X-X_m)}\right), \label{epsilong}\ee
where $s_\xi$ is the sign of $\xi$ and 
\be X\equiv \log\left(\frac{\chi_0}{T}\right), \qquad \epsilon\equiv  \frac{g^4}{6\bar\beta X},
\qquad g  \equiv \sqrt{\sum_b n_bm_b^2(\chi)/\chi^2+\sum_f m^2_f(\chi)/\chi^2}, 
\label{M2g2def}\ee
 \be X_m\equiv \frac12 \log\left(\frac{g^2 \bp^2}{3|\xi| \bar\beta \chi_0^2}\right). \label{XmDef} \ee
We also define $Y\equiv (4\pi)^2\bar\beta/g^4$.

When\footnote{In fact this remains true even if one only has $\epsilon_g\sim1$, as long as there are many degrees of freedom with dominant couplings (all of the same order of magnitude) to $\chi$~\cite{Salvio:2023ext,Cutrona:2026bwy}.} $\epsilon_g\ll1$ and in the small-$x$ expansions of Eqs.~\eqref{JBdef} and~\eqref{JFdef} the $x^{3/2}$ terms give a small contribution to $\bar V_{\rm eff}$ compared with the $x$ terms, one can start by considering only the leading $x$ terms   and  treat all the remaining terms as small perturbations. At the leading order (LO) in this expansion (which we refer to as the supercool expansion), we have 
\be \bar V_{\rm eff}(\chi,T)\approx \frac{m_{\rm eff}^2}{2} \chi^2 - \frac{\lambda}{4} \chi^4 \label{barVapp}, \ee
 where 
 \be  m_{\rm eff}^2 \equiv \frac{g^2 T^2}{12}-12\xi H_I^2\equiv m^2\left(1- s_\xi e^{2(X-X_m)}\right), \qquad m\equiv \frac{g T }{\sqrt{12}}, \qquad \lambda \equiv \bar\beta X.  \label{meffDef} \ee  

 If $\epsilon_g\sim1$, but there are not many degrees of freedom  with dominant couplings to $\chi$, the supercool expansion breaks down and one must replace it with an improved supercool expansion, for which the LO approximation of $\bar V_{\rm eff}$ includes a cubic term in $\chi$:
 \be \bar V_{\rm eff}(\chi,T) \approx \frac{m^2_{\rm eff}}{2} \chi^2-\frac{k}{3}\chi^3-\frac{\lambda}{4} \chi^4, \label{barVnlo}\ee
 where
  \be k\equiv \frac{\tilde g^3 T}{4\pi}, \qquad \tilde g^3 \equiv \sum_b n_bm_b^3(\chi)/\chi^3.\label{kdef}\ee
  In the improved supercool expansion  all terms beyond the order $x^{3/2}$ in the small-$x$ expansions of~(\ref{JBdef})-(\ref{JFdef}) are treated as small perturbations. 
  
  \subsection{The classic axion window}
\label{The classic axion window}

In order to account for DM through the misalignment mechanism~\cite{axionDMmis,Salvio:2021puw} and the decay of topological defects~\cite{axionDMstring,Salvio:2021puw} (with an order one initial misalignment angle)  and to elude axion detection one obtains respectively an upper (see e.g.~\cite{Kawasaki:2013ae}) 
and lower bound (see e.g.~\cite{Raffelt:1999tx}) on the order of magnitude of $f_a$:
\be 10^8 \, \mbox{GeV} \lesssim f_a \lesssim   10^{11} \, \mbox{GeV}. \label{bound-f}\ee
The upper bound is obtained by requiring that the axion field takes a value of order $f_a$ at early times, which is what we strongly expect, but is not necessarily the case. Also the precise value of the lower bound is  model dependent. Therefore  (\ref{bound-f}) should not be taken as sharp bounds, but it certainly gives a plausible range of $f_a$. Another source of uncertainty is introduced if one instead considers other sources of DM; in this case, indeed, the upper bound becomes stronger as it is obtained by requiring the axion contribution not to exceed the observed DM abundance\footnote{In the RSB scenario one can account for all observational  evidence for new physics (neutrino oscillations, DM and matter-antimatter asymmetry), for example, by introducing three right-handed neutrinos~\cite{Salvio:2023ext,Banerjee:2024cwv,Rescigno:2025ong}.}.

\begin{figure}[p]
		\centering
		\includegraphics[width=\linewidth,height=0.86\textheight,keepaspectratio]{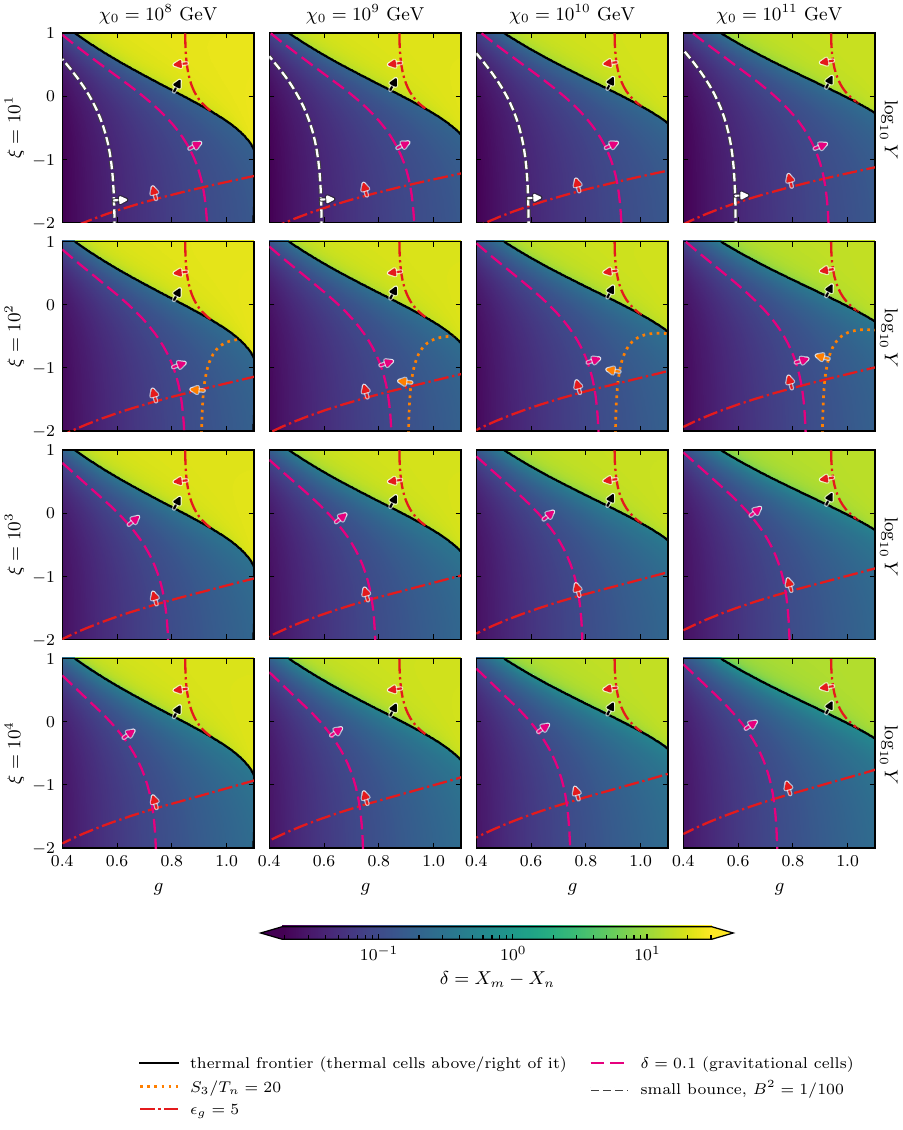}
		\caption{\it The nucleation temperature expressed as $\delta\equiv X_m-X_n$  in the improved supercool expansion at LO with $\gt=g$.   The arrows indicate the side  where the corresponding conditions hold:  $S_3/T_n>20$, $\epsilon_g<5$, $\delta>0.1$ on the gravitational cells, $\mathcal B^2<1/100$ and towards the thermal cells on the thermal frontier. For $\xi=10$ the gravitational cells do not satisfy $S_3/T_n>20$. We checked that the cut-off $\Lambda_J$ is much bigger than all relevant values of $\chi$ everywhere in this figure.}
		\label{fig:delta}
	\end{figure}

\begin{figure}[p]
		\centering
		\includegraphics[width=\linewidth,height=0.86\textheight,keepaspectratio]{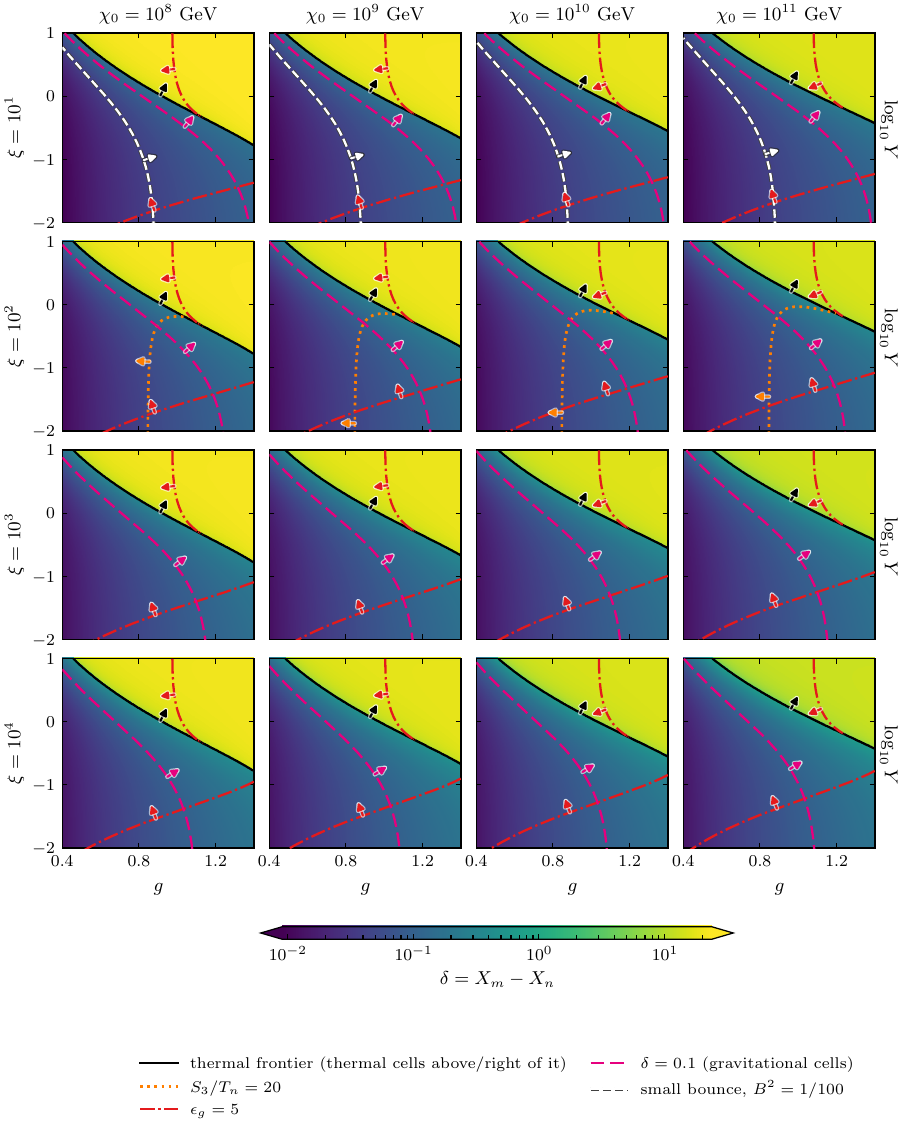}
		\caption{\it As Fig.~\ref{fig:delta}, but for $\gt=g/\sqrt[6]{3}$. This value of $\gt$ is realized when $\chi$ is the modulus of a complex scalar whose dominant interaction is a U(1) gauge interaction~\cite{Salvio:2023ext}. We checked that the cut-off $\Lambda_J$ is much bigger than all relevant values of $\chi$ everywhere in this figure.}
		\label{fig:deltaR}
	\end{figure}

\begin{figure}[p]
		\centering
		\includegraphics[width=\linewidth,height=0.86\textheight,keepaspectratio]{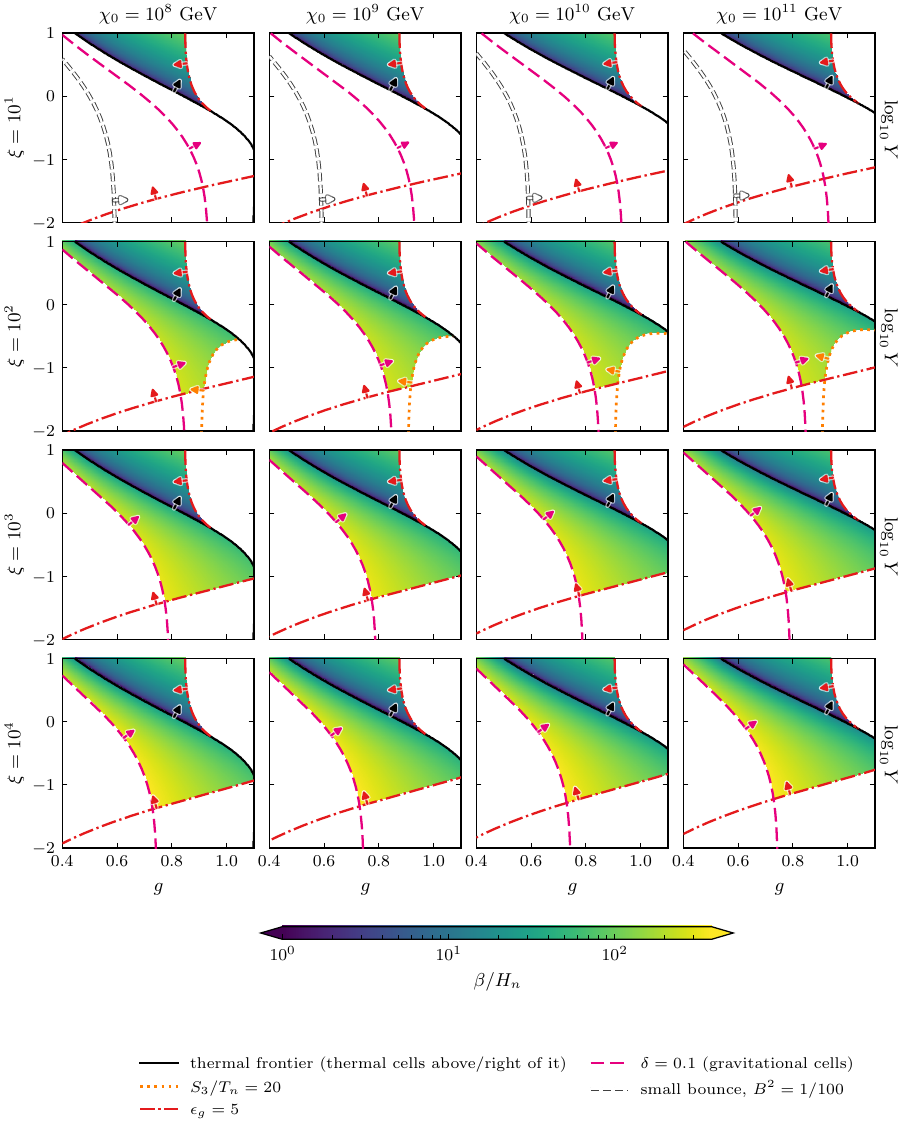}
		\caption{\it The inverse duration of the FOPT in the improved supercool expansion at LO with $\gt=g$. We use the same layout, grid, lines and arrows as in Fig.~\ref{fig:delta}. The gravitational cells are absent for $\xi=10$ because there the condition $S_3/T>20$ is never satisfied. We checked that the cut-off $\Lambda_J$ is much bigger than all relevant values of $\chi$ everywhere in this figure.}
		\label{fig:betaH}
	\end{figure}

\begin{figure}[p]
		\centering
		\includegraphics[width=\linewidth,height=0.86\textheight,keepaspectratio]{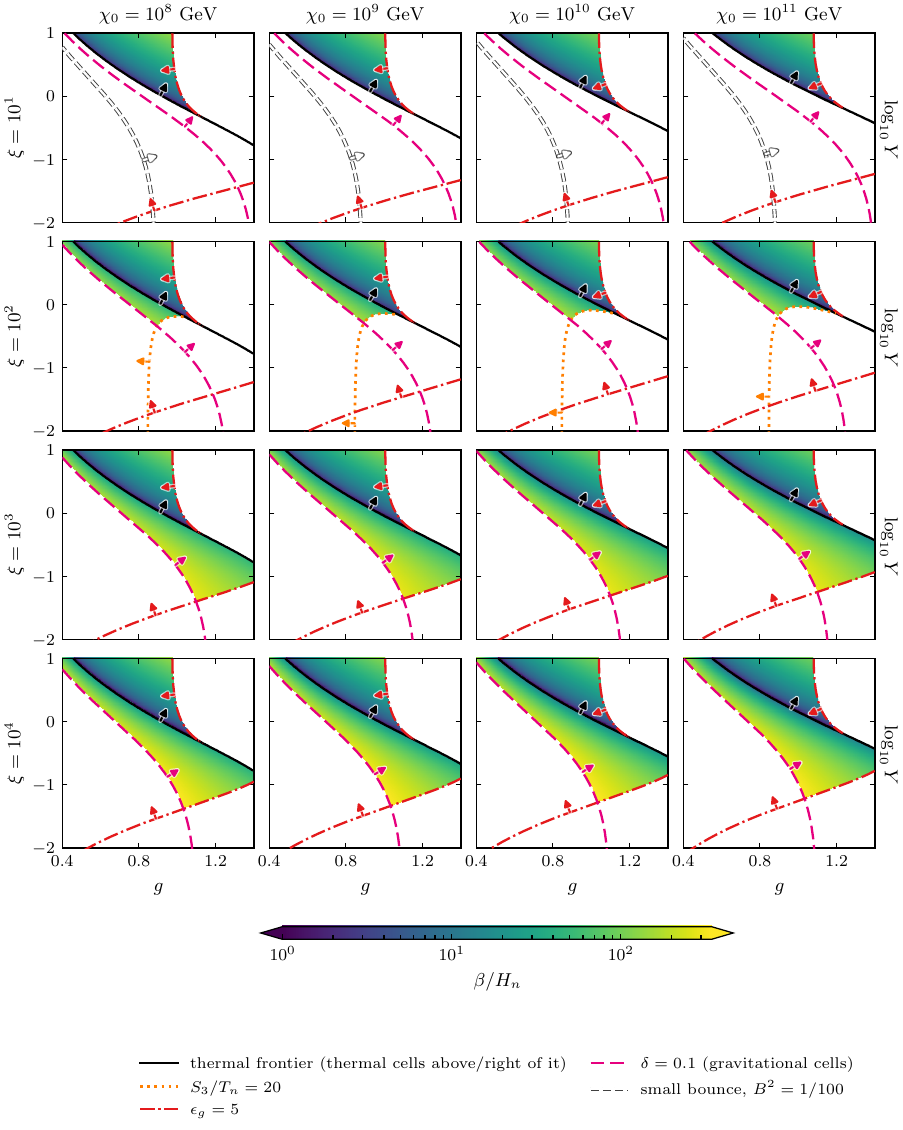}
		\caption{\it As Fig.~\ref{fig:betaH}, but for $\gt=g/\sqrt[6]{3}$ and using the same grid as in Fig.~\ref{fig:deltaR}.}
		\label{fig:betaHR}
	\end{figure}

In Figs.~\ref{fig:delta} and~\ref{fig:deltaR} we give $T_n$ expressed as 
\be \delta\equiv X_m-X_n,\ee
where $X_n\equiv\log(\chi_0/T_n)$,
  for the relevant range $10^8 \, \mbox{GeV} \leq \chi_0 \leq   10^{11} \, \mbox{GeV}$ using the methods of~\cite{Salvio:2023ext,Cutrona:2026bwy}. The corresponding values of $f_a$ can be computed once $s_\alpha$ is chosen. Refs.~\cite{Salvio:2023ext,Cutrona:2026bwy} employed the semiclassical expansion and an approximation in which the bounce~\cite{Coleman:1977py,Linde:1980tt,Coleman:1980aw,Linde:1981zj,Hawking:1981fz} has a size smaller than $\pi/H_I$. This approximation  holds in the region of parameter space that is relevant for GW production through the FOPT. The semiclassical expansion requires  the action $S_3/T$ of the time-dependent bounce solution to be large enough, while the above-mentioned small-bounce approximation requires $\mathcal B^2\equiv\frac{H_I^2}{\pi^2m_{\rm eff}^2(T_n)}$ to be small. Figs.~\ref{fig:betaH} and~\ref{fig:betaHR} then give $\beta/H_n$, where $H_n$ is the Hubble rate at $t_n$. In these figures we also indicate the region where $\delta$ is not small, because a smaller $\delta$ corresponds to larger values of $\beta/H_n$ (see Figs.~\ref{fig:betaH} and~\ref{fig:betaHR}), which suppress the GW spectrum, as will be clear in Sec.~\ref{Gravitational-wave predictions}.

\section{Reheating after Peccei-Quinn phase transitions}\label{Reheating after Peccei-Quinn phase transitions}

After supercooling the universe must be reheated.  If $\delta\chi$ decays into some SM particles with width $\Gamma_{\delta\chi}$ the reheating temperature $T_{\rm rh}$ is at least
\be T_{\rm rh}\gtrsim \min\left( \left(\frac{90 \Gamma^2_{\delta\chi}\bp^2}{\pi^2 g_*(T_{\rm rh})}\right)^{1/4},~T_{\rm eq}\right),\label{Trdef}\ee
where  
\be T_{\rm eq}\equiv \left(\frac{30 \Delta V}{\pi^2 g_*(T_{\rm rh})}\right)^{1/4}, \ee
$g_*(T)$ is the effective number of relativistic species in thermal equilibrium at temperature $T$ and $\Delta V$ is the vacuum energy density due to $\delta\chi$,   
 \be \Delta V = \frac{\bar\beta \chi_0^4}{16},\label{DeltaV} \ee
which represents the full energy budget of the system. Therefore, $T_{\rm eq}$ is the maximum value of $T_{\rm rh}$. When $T_{\rm rh}=T_{\rm eq}$ one has an essentially instantaneous energy transfer between $\delta\chi$ and the SM plasma. We therefore refer to this case as fast reheating.  

The mechanism described in this section is the standard perturbative contribution to reheating. Preheating through parametric resonance represents another contribution~\cite{Rescigno:2025ong}. However, as we will see, unavoidable decay channels of $\delta\chi$ are sufficient to realize fast reheating in any PQ RSB realistic model.

\subsection{Unavoidable reheating channels}

There are unavoidable decay channels of $\delta\chi$ into SM particles because of the following reason. As we have explained in Sec.~\ref{General framework}, the SM is part of the RSB theory. Moreover, as a result of the analysis of Sec.~\ref{The classic axion window}, $m_\chi$ is much larger than the electroweak scale in the region of parameter space where a valid $T_n$ exists. Indeed, 
\be m_\chi=\sqrt{\bar\beta}\chi_0=\frac{\sqrt{Y}g^2}{4\pi} \chi_0\gtrsim 10^7\sqrt{Y} g^2\, {\rm GeV}, \ee 
where in the last step we used $\chi_0 = f_a/s_\alpha\geq f_a\gtrsim 10^8$\,GeV,  
and looking at Figs.~\ref{fig:delta},~\ref{fig:deltaR},~\ref{fig:betaH} and~\ref{fig:betaHR} we see that  $\sqrt{Y} g^2$ is always large enough to allow $m_\chi$ to be much larger than the  electroweak scale for a valid $T_n$. We also checked that the same is true increasing $\chi_0$ up to $10^{15}\,$GeV, which can be relevant for very small values of $s_\alpha$.

Then, following the methods of~\cite{Rescigno:2025ong} we find that the decay channels $\delta\chi\to WW$ and $\delta\chi\to ZZ$, into two massive SM vector bosons allow fast reheating when
\begin{equation}
		N_{\rm bg}^2
		\gtrsim
		\frac{64\pi^2}{3\bar\beta^2}
		\frac{\chi_0^2}{\bar M_P^2},
		\label{eq:fasT_reheating_nbg}
	\end{equation}
	where $N_{\rm bg}$ counts the number of broken gauge generators, which has to be at least $3$ because the SM is part of the RSB theory. We checked that this condition is always satisfied whenever a valid solution of $T_n$ exists and the relevant energy scales are all much below $\Lambda_J$ (at least a couple of orders of magnitude), such that the effective field theory of gravity is valid. 
	%note that one has to take into account \eqref{eq:Lgauge} because there are gauge fields in the theory
	So we have $T_{\rm rh}=T_{\rm eq}$.
	
	Other decay channels into SM can be present in any PQ RSB models and  contribute to render the energy transfer between $\delta\chi$ and the SM particles even more efficient.

\subsection{Effect of heavy Peccei-Quinn quarks}

There are also classes of decay channels that can exist only in a subset of PQ RSB models. For example, here we illustrate a decay channel opened by heavy PQ quarks, namely quarks that are much heavier than  $m_\chi$ and are charged under U(1)$_{\rm PQ}$, as is the case in KSVZ-like axion models~\cite{Kim:1979if}. 

Along the flat direction $\phi_a = \nu_a \chi$. The corresponding Yukawa interactions then read  
\be - \frac{1}{2}(Y_{ij}^a\nu_a \chi \psi_i\psi_j+ \text{h.c.}).\ee
We can choose a fermion  basis such that $Y^a \nu_a \chi_0$   is diagonal, whose diagonal elements have absolute values equal to the fermion masses $m_i$ in the PQ sector,  where the $Y^a$ are the Yukawa matrices with elements $Y^a_{ij}$.
%see paper with Rescigno on reheating
 In this basis also the interaction term between the fermions and  $\delta \chi = \chi-\chi_0$ is diagonalized 
 \be - \frac{1}{2}(y_i \delta\chi \psi_i\psi_i+ \text{h.c.}). \label{Yukdelta}\ee
where the couplings $y_i$ are the diagonal elements of $Y^a \nu_a$. Suppose that a number $N_{hf}$ of these fermions are much heavier than $\delta\chi$. This is typically  the case because $m_\chi$ is loop suppressed. If these heavy fermions are charged under the SM color group,  integrating them out  generates an effective interaction between gluons and  $\delta\chi$, 
\be \Lag^{\chi g}_{\rm eff} \sim \sum_{i=1}^{N_{hf}}\frac{y_i g_s^2 }{(4\pi)^2 m_i} \delta\chi G_{\mu\nu}G^{\mu\nu}\sim \frac{N_{hf}g_s^2 }{(4\pi)^2 \chi_0} \delta\chi G_{\mu\nu}G^{\mu\nu}\ee 
where $g_s$ and $G_{\mu\nu}$ are, respectively, the gauge coupling and the field strength of the SM color group. If the interactions in~\eqref{Yukdelta} break P also an analogous term with $G_{\mu\nu}G^{\mu\nu}$ replaced by $\epsilon_{\mu\nu\rho\sigma}G^{\mu\nu}G^{\rho\sigma}$, with the Levi-Civita symbol $\epsilon_{\mu\nu\rho\sigma}$, can appear.

This effective interaction leads to the following decay rate into two gluons:
\be \Gamma_{\delta\chi\to gg} \sim  \frac{g_s^4 N_{hf}^2\bar\beta^{3/2}}{(4\pi)^5}\chi_0,\ee 
which further contributes to the decay rate of $\delta\chi$ and renders the energy transfer to the SM particles even more efficient.

\section{Gravitational-wave predictions}\label{Gravitational-wave predictions}

Let us consider now the GWs produced by the PQ FOPTs described above.  Here we study  GWs from collisions of vacuum bubbles, produced by these FOPTs. This phenomenon is the typical source of GWs in our scenario. Other sources, such as  turbulence and sound waves in the cosmic fluid,  can become relevant if  $\xi$ is so large and positive that supercooling is significantly reduced (because the barrier in $\bar V_{\rm eff}$ is significantly lowered). However, when this happens $\delta$ is suppressed and a small $\delta$ leads to a large $\beta/H_n$, as we have seen in Sec.~\ref{The classic axion window}. On the other hand, a large $\beta/H_n$  suppresses the GW spectrum (see e.g.~\cite{Caprini:2015zlo}) and therefore vacuum bubble collisions remain the main source of GWs in our scenario when we have the best chance of detectability.

 In the presence of supercooling  today's GW spectrum\footnote{The spectral density $\Omega_{\rm GW}$ is defined  as usual by
\be \Omega_{\rm GW}(f) \equiv \frac{f}{\rho_{\rm cr}}\frac{d\rho_{\rm GW}}{df},\ee 
where $\rho_{\rm cr}\equiv	3H_0^2\bp^2$  is the critical energy density, $H_0$ is today's value of the Hubble rate and $\rho_{\rm GW}$ is the energy density of the stochastic background. The constant $h$ is then defined through $H_0 \equiv 100\,  h\, {\rm km \, s}^{-1} {\rm Mpc}^{-1}$.} 
due to vacuum bubble collisions is well approximated by~\cite{LV2208,LV2511,Cutrona:2026bwy}
\begin{equation}
h^2\Omega_{\rm GW}(f)=1.67\times10^{-5}\left(\frac{100}{g_*(T_{\rm rh})}\right)^{1/3}\left(\frac{H_n}{\beta}\right)^2 S(f),
\label{eq:GWspectrum_exp}
\end{equation}
where $T_{\rm rh}$ is the temperature of reheating after the FOPT and  the shape is
\begin{equation}
S(f)=\frac{A\,(a+b)^c}{\bigl[b\,(f/f_{\rm peak})^{-a/c}+a\,(f/f_{\rm peak})^{b/c}\bigr]^c},
\qquad a\approx3.08,\quad b\approx0.98,\quad c\approx1.91 ,
\label{eq:S_exp}
\end{equation}
with peak amplitude and peak frequency given, respectively, by
\begin{equation}
A\approx0.0378\,F_A(\beta/H_n),\qquad
f_{\rm peak}\approx\frac{1.33}{2\pi}\,F_f(\beta/H_n)\,\frac{\beta}{H_n}\,h_*,
\label{eq:peak_exp}
\end{equation}
where
\begin{equation}
h_*=1.65\times10^{-5}\,{\rm Hz}\,\frac{T_{\rm rh}}{100\,{\rm GeV}}\left(\frac{g_*(T_{\rm rh})}{100}\right)^{1/6}.
\label{eq:hstar}
\end{equation}
The factors $F_A$ and $F_f$  take into account the expansion of the universe during the FOPT and have been determined so far for $\beta/H_n\ge4$, when they are approximately given by
\begin{equation}
F_A(x)\approx1+1.10\,\bigl(1-e^{1/\sqrt x}\bigr),\qquad F_f(x)\approx1+1.75\,x^{-0.99}.
\label{eq:FfFA}
\end{equation}
The form of $S(f)$ in~\eqref{eq:S_exp} holds at $f$ larger than 
\begin{equation}
f_H=\frac{h_*}{2\pi}\Bigl[1-0.6\,\left(\frac{\beta}{H_n}\right)^{-0.67}\Bigr],
\label{eq:fH}
\end{equation}
while  below $f_H$
the spectrum is $S(f)=S(f_H)\,(f/f_H)^3$.

  A GW background acts as an extra radiation component and is  constrained by big-bang nucleosynthesis (BBN) measurements of primordial elements~\cite{Boyle:2007zx,Stewart:2007fu,Kohri:2018awv}. This leads to a constraint on $\Omega_{\rm GW}$, ``the BBN bound", that has been discussed in Ref.~\cite{Salvio:2023qgb}.

\begin{figure}[t!!]
		\centering
		\includegraphics[width=0.95\textwidth]{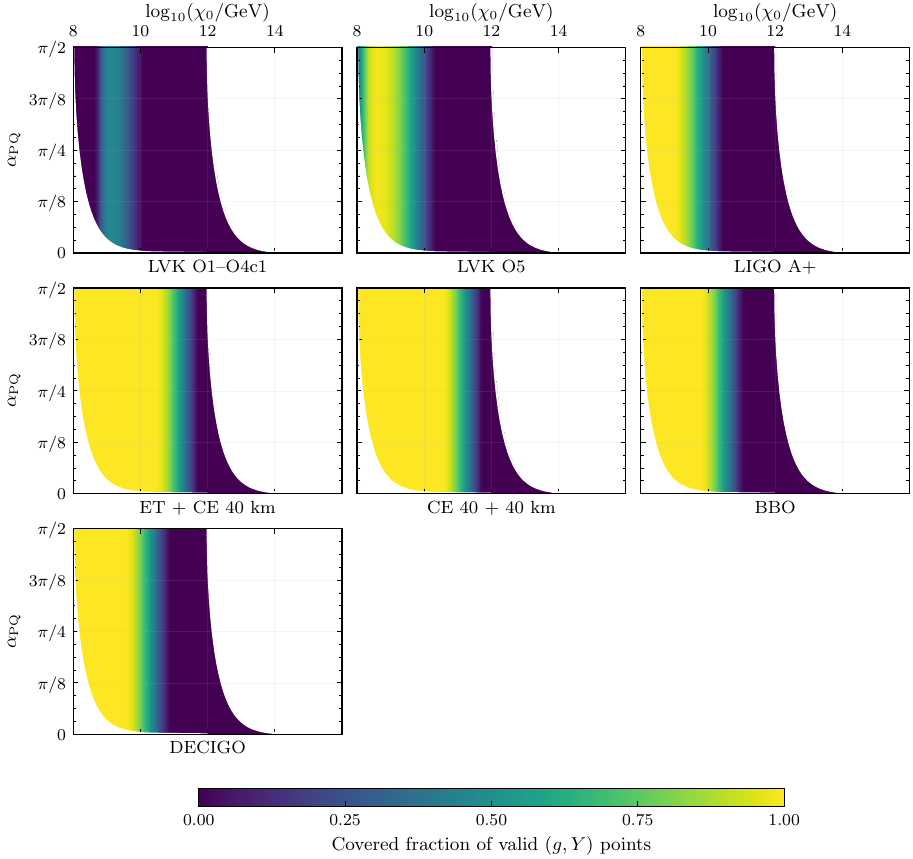}
		\caption{\it Fraction  of thermal cells that are within the reach of the  GW detectors mentioned in the text and are  computed with the supercool expansion at LO for $10^8 \text{ GeV} \leq f_a \leq 10^{12} \text{ GeV}$. We set 
$g_*(T_{\rm eq})= 110$ and we required $\epsilon<1$ and $\beta/H_n\ge4$ (for which~\eqref{eq:FfFA} holds). %and, for the sensitivity thresholds that are valid for power-law spectra only, we also imposed $|\frac{d^2\log\Omega_{\rm GW}(f)}
		%{d(\ln f)^2}|<0.01$.  
		}
		\label{fig:pq-alpha-logchi0-reach}
	\end{figure}

\begin{figure}[t!!]
		\centering
		\includegraphics[width=0.96\textwidth]{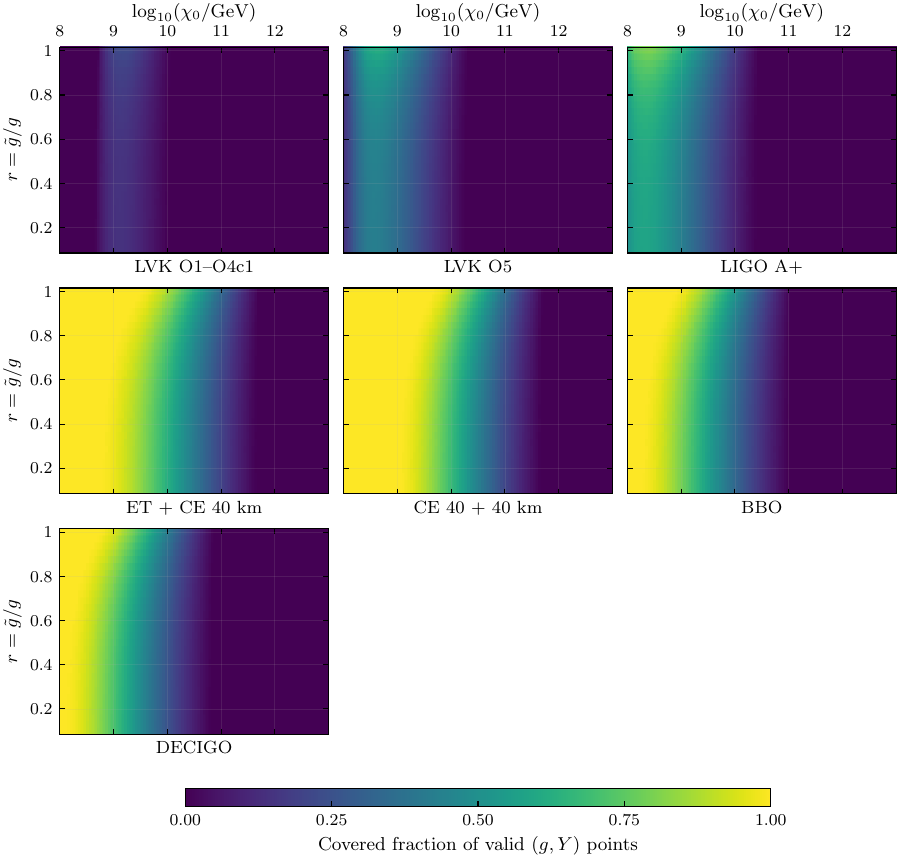}
		\caption{\it Fraction of thermal cells that are within the reach of the  GW detectors mentioned in the text and are  computed with the improved supercool expansion at LO. We set 
$g_*(T_{\rm eq})= 110$, we required $\epsilon<5$ and $\beta/H_n\ge4$ (for which~\eqref{eq:FfFA} holds). %and, for the sensitivity thresholds that are valid for power-law spectra only, we also imposed $|\frac{d^2\log\Omega_{\rm GW}(f)}
		%{d(\ln f)^2}|<0.01$.  
		}
		\label{fig:improved-coverage}
	\end{figure}

\begin{figure}[t!!]
		\centering
		\includegraphics[width=\linewidth,height=0.86\textheight,keepaspectratio]{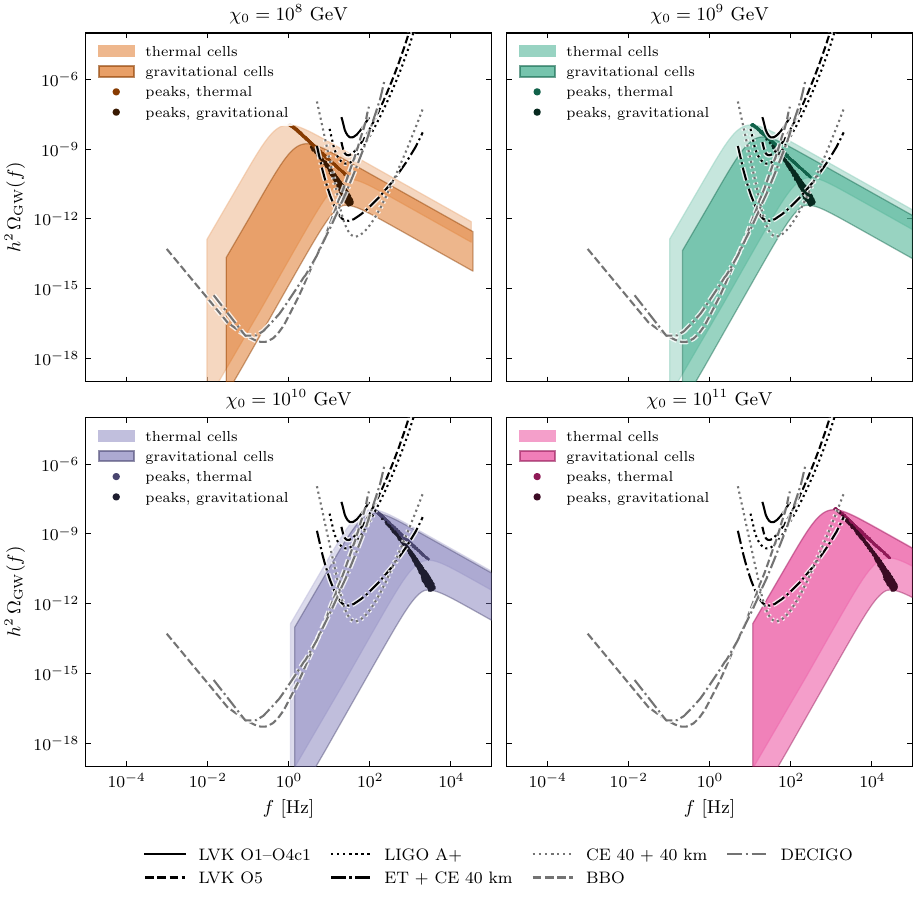}
		\caption{\it Theoretical predictions  for $\Omega_{\rm GW}$ obtained with  the improved supercool expansion at LO for $\gt=g$ and compared with the sensitivities of several current and proposed GW detectors (see the text). Gravitational cells are in darker colors. The dots are the peaks of the predictions. We set 
$g_*(T_{\rm eq})= 110$. The other parameters are varied by keeping the four conditions in Fig.~\ref{fig:delta} satisfied, with $\xi$ up to $10^4$ and $\beta/H_n\ge4$. The BBN bound does not give additional constraints. The bands are drawn from $f_{\rm peak,min}/100$ to $1000\,f_{\rm peak,max}$, with $f_{\rm peak,min}$ and $f_{\rm peak,max}$ the smallest and the largest $f_{\rm peak}$ of the cells of the band. We checked that the cutoff $\Lambda_J$ is much bigger than all relevant values of $\chi$ everywhere.}
		\label{fig:spectra}	\end{figure}

\begin{figure}[t!!]
		\centering
		\includegraphics[width=\linewidth,height=0.86\textheight,keepaspectratio]{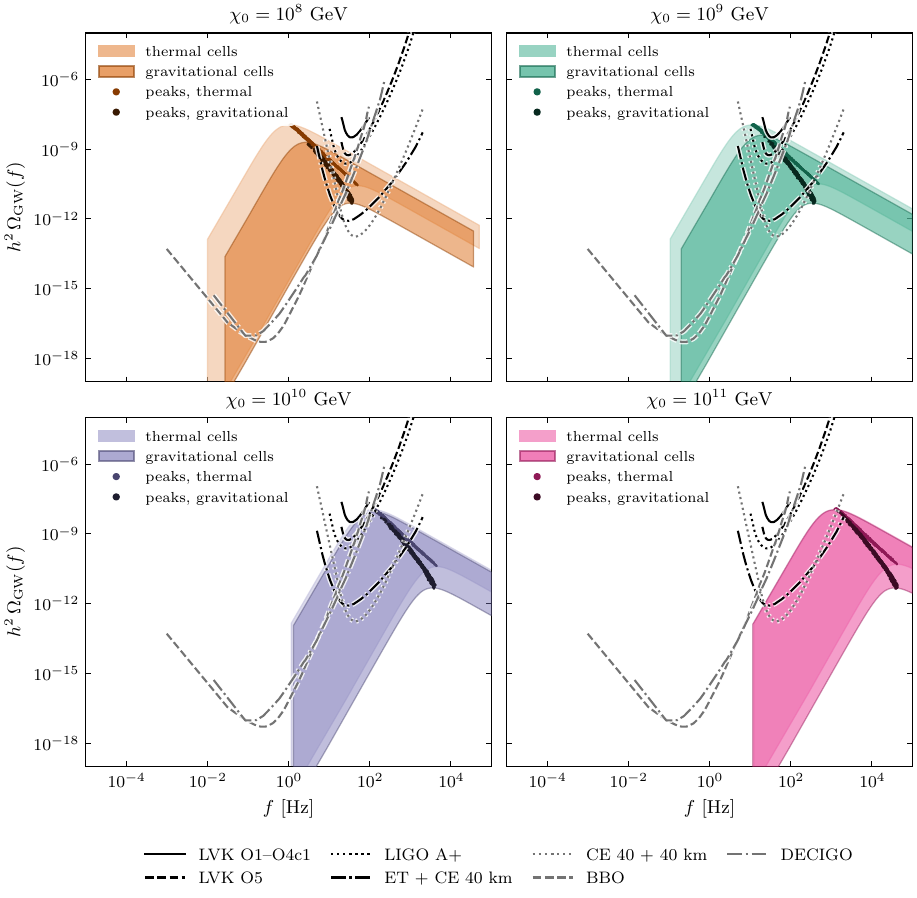}
		\caption{\it As Fig.~\ref{fig:spectra}, but for $\gt=g/\sqrt[6]{3}$}
		\label{fig:spectraR}
	\end{figure}

In Figs.~\ref{fig:pq-alpha-logchi0-reach},~\ref{fig:improved-coverage},~\ref{fig:spectra} and~\ref{fig:spectraR} we show our theoretical predictions for $\Omega_{\rm GW}$ from PQ FOPT in the RSB scenario taking into account the sensitivities of several current and proposed GW detectors: LVK runs O1-O4c1~\cite{LIGOScientific:2026mjf} and O5~\cite{LIGOO5}, LIGO A+~\cite{LIGOO5,KAGRA:2021kbb,LIGOScientific:2023vdi},
% LISA  sensitivity and power-law sensitivity (PI)~\cite{Babak:2021mhe}, 
an Einstein Telescope (ET) array combined with a Cosmic Explorer (CE) in the US (ET+CE 40\,km) and two CE detectors in the US with 40 km arm lengths (CE 40+40\,km)~\cite{Evans:2021gyd}, BBO and DECIGO (for power law spectra)~\cite{Thrane:2013oya,Dev:2019njv}. We observe that, some regions of the parameter space have already been probed by LVK, which gives non-trivial constraints, and both the thermal and gravitational cells will be tested by future GW observations. In Figs.~\ref{fig:pq-alpha-logchi0-reach} and~\ref{fig:improved-coverage} we focus on the thermal cells, while in Figs.~\ref{fig:spectra} and~\ref{fig:spectraR} we also include the gravitational cells. In Figs.~\ref{fig:pq-alpha-logchi0-reach} we also varied $\chi_0$ to fill the axion window $10^8 \text{ GeV} \leq f_a \leq 10^{12} \text{ GeV}$. These figures indicate that the maximal value of $\chi_0$ of observational interest  is below the $10^{12}\,$GeV scale.

	 \section{Gravity and the axion-quality problem}\label{Gravity and the axion-quality problem}

The axion-quality problem can be avoided if the gravitational interactions are  softened (compared to their behavior in Einstein's theory)  above and only above a certain energy scale $\Lambda_G<\bp$. This scenario, a.k.a. ``softened gravity" is well  motivated because it also allows us to render the hierarchy between the Higgs mass and $\bp$ natural if $\Lambda_G\lesssim10^{11}\,$GeV~\cite{Giudice:2014tma}, according to 't Hooft's definition of naturalness\footnote{This criterion can be made compatible with axions even if $f_a$ is much larger than the Higgs mass~\cite{Farina:2013mla}.}~\cite{tHooft:1979rat}. Given that gravity is softened at all energies above $\Lambda_G$ and Einstein gravity is already very weak much below $\bp$, in this scenario all gravity contributions to the effective action can be well described by perturbation theory.  This means that the above-mentioned non-perturbative Planckian corrections expected to spoil all global symmetries in Einstein's theory are actually negligible in softened gravity.

Since we considered GWs generated by PQ FOPTs in Sec.~\ref{Gravitational-wave predictions}, we should now understand if the softening of gravity at scales $\gtrsim\Lambda_G$ affects the GW spectrum from PQ FOPTs. At nucleation the bubbles have the characteristic length scale $R_b\sim m_{\rm eff}^{-1}$~\cite{Salvio:2023qgb,Salvio:2023ext,Cutrona:2026bwy,Cutrona:2026mxm}. When the phase transition completes $\xi$ is never large and negative~\cite{Cutrona:2026bwy} and one finds  $m_{\rm eff}\lesssim m\lesssim T_n$, where in the last step we used the perturbativity condition on $g$. On the other hand, supercooling means that $T_n =\exp(-X_n)\chi_0\ll\chi_0$. After nucleation the bubbles expand and so their characteristic energy scale is even smaller. Therefore, for $\Lambda_G\gg e^{-X_n}\chi_0$ the modification due to the softening of gravity can be neglected in the calculation of GW spectrum.  For the thermal cells the validity of the (improved) supercool expansion requires $\epsilon\lesssim1$ which, together with the perturbativity condition $Y\lesssim1$ implies that $X_n$ is at least of order a few tens. In the gravitational cells $X_n$ is of the same order of $X_m$, which is also of order a few tens~\cite{Cutrona:2026bwy}, see~\eqref{XmDef}. The maximal value of $\chi_0$ of observational interest  is below the $10^{12}\,$GeV scale (see e.g.~Figs.~\ref{fig:pq-alpha-logchi0-reach} and~\ref{fig:improved-coverage}) so the condition $\Lambda_G\gg e^{-X_n}\chi_0$ is very mild and one can easily accomodate the softened gravity solution to the Higgs-mass hierarchy problem and to the axion-quality problem without modifying the GW spectrum.  
%In the most extreme case $\chi_0\sim10^{15}\,$GeV gravitational cells do not appear in the EFT because they would require $\xi\gg1$ but then $\xi \chi_0^2$ would be rather close to $\bp$ to trust the EFT. So to have gravitational cells you should lower $\chi_0$ lowering the scale $e^{-X_n}\chi_0$ by some orders of magnitude.

 In the classically scale-invariant scenario considered in this work, modulo total covariant derivative (which contribute only to the action as boundary terms), the gravity Lagrangian is given by~\cite{Salvio:2020axm}
\be \mathscr{L}^{\rm ns}_{\rm gravity} \equiv  \frac{R^2}{6f_0^2}   - \frac{W^2}{2 f_2^2} -\frac12\xi_{ab} \phi_a\phi_b R \label{agLag}\ee
where $W^2$ is the ``square" of the Weyl tensor $W_{\mu\nu\rho\sigma}$,
 \be W^2\equiv W_{\mu\nu\rho\sigma}W^{\mu\nu\rho\sigma} = R_{\mu\nu\rho\sigma}R^{\mu\nu\rho\sigma} - 2R_{\mu\nu}R^{\mu\nu} + \frac13 R^2. \ee
 Note that  all the terms in $\mathscr{L}^{\rm ns}_{\rm gravity}$  are generically required by renormalizability. Indeed, if they are omitted at the classical level, quantum corrections generate them (even including only matter loops): we have already discussed the non-minimal couplings, the fact that the quadratic-in-curvature terms  in~(\ref{agLag}) are generated by loops of matter fields was originally showed in~\cite{Utiyama:1962sn}. In fact the theory with gravity Lagrangian given in~(\ref{agLag}) is renormalizable even including quantum corrections from the metric~\cite{Stelle:1976gc,Salvio:2014soa,Barvinsky:2017zlx}.
 
 At low energies $\bp$ and $\Lambda_0$ has to appear somehow, in order for this scenario to be viable. It is known that this can happen through a gravitational version of the perturbative RSB mechanism described in Sec.~\ref{General framework}, but this leaves the smallness of the observed value of $\Lambda$ unexplained~\cite{Salvio:2014soa,Kannike:2015apa,Salvio:2017qkx,Salvio:2017xul,Salvio:2019wcp}. It was recently pointed out that a possible explanation of $\Lambda$ can be found in an unimodular version of gravity with the quadratic-in-curvature terms in~(\ref{agLag}) using the anthropic principle through a multiverse made by different eras in a single big bang~\cite{Salvio:2024vfl}. In unimodular gravity the volume of spacetime is not dynamical (the ``unimodular condition") and $\Lambda$ emerges as an arbitrary integration constant rather than a coefficient in the action~\cite{Percacci:2017fsy}. However,   in~\cite{Salvio:2024vfl} $\bp$ was not generated radiatively.
 
 It would be not completely satisfactory to address the strong-CP problem and the Higgs-mass naturalness problem, without an explanation of $\Lambda$. Therefore, we here illustrate a mechanism to radiatively generate $\bp$ in the theory with gravity Lagrangian given in~\eqref{agLag}, keeping the explanation of $\Lambda$ in~\cite{Salvio:2024vfl} intact. The Planck mass can be successfully generated without unexplained tiny numbers by introducing a new gauge sector that becomes strongly coupled around the Planck scale~\cite{Adler:1982ri}. Theories of this type that induce a positive Newton constant are known~\cite{Donoghue:2017vvl}. However, in non-unimodular versions of gravity, this strong dynamics has also the unwanted effect of generating a Planck-size present-day vacuum energy and therefore a cosmological constant  of the same size. The unimodular condition allows us  to avoid this result because, as remarked, $\Lambda$ then emerges as an integration constant rather than a coefficient in the action and it is therefore insensitive to any contribution to the vacuum energy. Let us also remark that we can implement the generation of $\bp$ proposed by~\cite{Donoghue:2017vvl} in a fully classically scale-invariant theory. Ref.~\cite{Donoghue:2017vvl}, using lattice data~\cite{Chen:2005mg}, showed that in a (no-scale) pure SU(3) Yang-Mills theory the induced Newton constant is positive. The data of~\cite{Chen:2005mg} were obtained considering the case of a colour SU(3) theory, corresponding to the observed strong interactions. This results in a Planck mass around the GeV scale, which is of course too small to be phenomenologically viable. However, thanks to the classical scale invariance of the pure Yang-Mills theory we are able to scale up this result to the Planck scale: the only free dimensionful parameter in such theory is the confining scale and we are therefore  able to take it to be around the Planck scale. This is the way $\bp$ is defined\footnote{In~\cite{Salvio:2024vfl,Salvio:2022mld,SalvioUGnm} a pseudo-Nambu-Goldstone boson was used to trigger inflation. This boson can be the manifestation of a QCD-like strong sector as discussed in~\cite{Salvio:2021lka}. That QCD-like strong sector can also be made classically scale invariant along the lines of Sec.~\ref{General framework}.}. 
% The natural inflation discussed in the paper ``unimodular quadratic gravity ..." can be made classically scale invariant by introducing a scalar in the construction of Appendix ``A possible microscopic origin of $V(\phi)$ and $F(\phi)$" of NatScalaron.tex, whose VEV, generated radiatively, gives mass to the tilde-quarks through Yukawa couplings. That scalar can be made inactive during inflation by taking its non-minimal coupling negative and large enough.
 
 One can realize softened gravity in this construction. Once $\bp$ is radiatively induced the gravitational interactions are softened above~\cite{Salvio:2020axm}
 \be\Lambda_G=\max\left(|1+6\xi_H|^{1/4}M_0, M_2\right)\ll \bp\label{LambdaG1}  \ee 
 %The interactions of the scalaron with the SM particles are absent modulo small radiative corrections apart from the Higgs if \xi_H\neq-1/6. Setting \xi_H\to-1/6 one can suppress that interaction too. Since gravity as we know it is the interaction between known particles this is sufficient to validate \eqref{LambdaG1}.
 if $|1+6\xi_H|^{1/4}f_0\ll1$ and $f_2\ll1$. Here $M_0\equiv f_0\bp/\sqrt{2}$, $M_2\equiv f_2\bp/\sqrt{2}$ and $\xi_H$ is the non-minimal coupling of the Higgs doublet $\mathcal{H}$, which appears in $\mathscr{L}$ as $-\xi_H |\mathcal{H}|^2 R$. Therefore, for sufficiently small values\footnote{In~\cite{Salvio:2019ewf,Salvio:2024joi} it was also pointed out that these small values can be motivated by inflation and can independently explain the homogeneity and isotropy of the universe, keeping the theory observationally viable.} of $|1+6\xi_H|^{1/4}f_0$ and $f_2$  this classically scale-invariant construction addresses the axion quality problem and the Higgs-mass naturalness problem. The unitarity of this theory can be achieved through appropriate quantizations~\cite{Anselmi:2017ygm,Salvio:2018kwh,Donoghue:2019fcb,Salvio:2019wcp,Salvio:2024joi}.

\section{Conclusions}\label{Conclusions}

%checked logic ad equations up to here

In this paper we have studied PQ FOPTs in RSB theories using a model-independent approach, which is valid when $\epsilon_g$ is at most of order one, in general classically scale-invariant theories. The focus was on the region of parameter space that is relevant for GW production. 

We have investigated key properties of the FOPTs, such as $T_n$ and $\beta/H_n$, paying special attention to the classic axion window and allowing for general non-minimal coupling, $\xi_{ab}$, and a general mixing between the flat-direction field $\chi$ and the scalar fields in the axion sector. 

The SM is part of the RSB theory because the axion sector necessarily features sizable couplings with the SM (at least through gluons). This implies that reheating is fast because the decay rates of $\delta\chi$ into $WW$ and $ZZ$ are sufficiently large, at least when Einstein gravity can be in its regime of validity. However, we also studied the decay into two gluons mediated by heavy PQ quarks.

The predicted GW spectrum was then evaluated taking into account the expansion of the universe and compared with the sensitivities of current and future GW detectors. Some regions of parameter space are already probed and constrained by LVK, other regions can be tested by future GW observations. 

Finally, we also investigated a solution to the axion-quality problem, which is based on the requirement that the gravitational interactions are softened above a certain scale $\Lambda_G$. 't Hooft naturalness of the hierarchy between the Higgs mass  and $\bp$ can be achieved for $\Lambda_G\lesssim10^{11}\,$GeV. We showed that the GW spectrum is not reduced by this mechanism for values of $f_a$ of observational interest. We also found that this softening of  gravity can be realized in a classically scale-invariant scenario where the particle masses and $\bp$ are all radiatively generated and the value of $\Lambda$ can be explained through a combination of unimodular gravity and the anthropic principle. We discussed a scenario of this sort where $\bp$ is induced  by the strong dynamics of a new gauge sector. Neutrino oscillations, DM, matter-antimatter asymmetry and inflation can also be accommodated. 

\subsubsection*{Acknowledgments}
We thank Francesco Rescigno for useful discussions.

%\appendix

 \vspace{1cm}
 %\newpage
\footnotesize
\begin{multicols}{2}

\end{multicols}

\end{document}